\documentclass[10pt,conference,compsoc]{IEEEtran}
\usepackage{balance}
\IEEEoverridecommandlockouts
\usepackage[T1]{fontenc}
\usepackage{cite}
\usepackage{array}
\usepackage{booktabs,amsmath,amssymb,amsthm,url,graphicx,tikz}
\usepackage[ruled,noline]{algorithm2e}
\SetInd{0.4em}{0.6em}\SetAlCapHSkip{0pt}
\usetikzlibrary{positioning,calc,arrows.meta,decorations.pathreplacing}
\usepackage{pgfplots}\pgfplotsset{compat=1.18}
\newtheorem{theorem}{Theorem}
\newtheorem{proposition}{Proposition}

\theoremstyle{definition}
\newtheorem{definition}{Definition}
\newtheorem{remark}{Remark}
\newcommand{\Ppart}{P_{\mathrm{reach}}}
\AtBeginDocument{}
\newcommand{\ETwoScenarios}{20}
\newcommand{\ETwoViolations}{12}
\newcommand{\ETwoBenign}{8}
\newcommand{\ETwoSteps}{30}

\newcommand{\ETwoTemporal}{4}
\newcommand{\ETwoSpatial}{4}
\newcommand{\ETwoSemantic}{4}

\newcommand{\ETwoAssets}{8}
\newcommand{\ETwoFabricTP}{12}

\newcommand{\ETwoBenignClean}{8}

\newcommand{\ETwoNemoTraceTraceLevelTP}{0}
\newcommand{\ETwoTraceLevel}{4}

\newcommand{\ScsFabDisc}{7}

\newcommand{\ScsRawTraceDisc}{0}

\newcommand{\ScsRawTraceInv}{2}

\newcommand{\ScsNemoTraceDisc}{0}

\newcommand{\ScsPairs}{8}

\newcommand{\ScsOrder}{4}
\newcommand{\ScsTiming}{4}

\newcommand{\EndoScenarios}{5}
\newcommand{\EndoBlinded}{3}

\newcommand{\EndoOneUnconfirmed}{2}

\newcommand{\EndoFiveUnconfirmed}{2}

\newcommand{\ScaleTopologies}{135}
\newcommand{\ScaleSequences}{6750}
\newcommand{\ScaleViolations}{1470}

\newcommand{\ScaleSilentClearAtZero}{0.0}
\newcommand{\ScaleSilentClearAtOne}{67.6}

\newcommand{\ScaleFalseFlagMin}{7.4}
\newcommand{\ScaleFalseFlagMax}{9.8}
\newcommand{\ScaleUnkBenignMin}{40.6}
\newcommand{\ScaleUnkBenignMax}{46.9}

\newcommand{\ScaleDeadAgentFalseFlag}{70.5}

\newcommand{\ScaleNMin}{16}
\newcommand{\ScaleNMax}{64}

\newcommand{\RbPeriod}{0.5}

\newcommand{\RbLastSeq}{21}
\newcommand{\RbSentAfter}{53}

\newcommand{\RbGapDetectMs}{15}
\newcommand{\RbCmdAfter}{3.1}

\newcommand{\FcPlaybooks}{1654}

\newcommand{\FcIsolate}{92}

\newcommand{\FcSelfBlind}{16}

\newcommand{\FcSelfBlindPct}{17.4}

\newcommand{\ThWorldsThree}{2{,}964}      %
\newcommand{\ThMixedOpenThree}{28}        %
\newcommand{\ThMixedFieldsThree}{26}      %
\newcommand{\ThWorldsFour}{51{,}888}      %
\newcommand{\ThMixedOpenFour}{1{,}120}    %
\newcommand{\ThMixedFieldsFour}{1{,}064}  %
\newcommand{\ThTagUnkDefThree}{2{,}589}   %

\newcommand{\RevTagTenWithheld}{9}

\newcommand{\RevAlgTenWithheld}{3}

\newcommand{\RevTagTwentyFiveWithheld}{11}

\newcommand{\RevAlgTwentyFiveWithheld}{0}

\newcommand{\RevTagFiftyWithheld}{29}

\newcommand{\RevAlgFiftyWithheld}{3}

\newcommand{\RevBenignRunsPerRate}{48}

\newcommand{\RevTagFalseFlag}{4}

\newcommand{\RevScaleBracketUnkMin}{7.4}
\newcommand{\RevScaleBracketUnkMax}{9.8}

\begin{document}
\title{Runtime Monitoring of Automated Cyber Response under Action-Dependent Evidence Loss}
\author{
\IEEEauthorblockN{Nikolaos Kekatos\IEEEauthorrefmark{1},
Georgios Koutidis\IEEEauthorrefmark{1},
Mihaela Curca\IEEEauthorrefmark{2},\\
Theodoros Nestoridis\IEEEauthorrefmark{1},
Alexios Lekidis\IEEEauthorrefmark{3} and
Stylianos Basagiannis\IEEEauthorrefmark{4}}
\IEEEauthorblockA{\IEEEauthorrefmark{1}Clone Systems, Larnaca, Cyprus, $\{$nkekatos, gkoutidis, tnestoridis$\}$@clone-systems.com}
\IEEEauthorblockA{\IEEEauthorrefmark{2}Romanian National Cyber Security Directorate (DNSC), Bucharest, Romania, mihaela.curca@dnsc.ro}
\IEEEauthorblockA{\IEEEauthorrefmark{3}University of Thessaly, Greece, alekidis@uth.gr\quad
\IEEEauthorrefmark{4}International Hellenic University, Greece, basagiannis@ihu.gr}
}
\maketitle
{\renewcommand{\thefootnote}{}\footnotetext{\copyright~2026 IEEE. Personal use of this material is permitted. Permission from IEEE must be obtained for all other uses, in any current or future media, including reprinting/republishing this material for advertising or promotional purposes, creating new collective works, for resale or redistribution to servers or lists, or reuse of any copyrighted component of this work in other works. This work has been accepted for publication in the workshop proceedings of the 2026 IEEE International Conference on Big Data (BigData 2026), 9th Annual Workshop on Cyber Threat Intelligence and Hunting (CyberHunt 2026).}}

\begin{abstract}
In this paper, we study the admission of automated response actions in security operations centres when the actions themselves remove the evidence that later decisions need. Playbooks and language-model agents select responses at run time, such as blocking addresses and isolating hosts, and each response changes the network and the telemetry that the next decision relies on. Current validators judge each action in isolation, although many safety requirements depend on the combined effect of several actions, for example that a critical server stays reachable from a critical peer. Herein, we consider such sequence-level requirements when the response itself causes the evidence loss. We prove that no validator that sees one action at a time is both sound and complete for them, and that no monitor with two verdicts is both sound and complete for reachability under this loss. We propose a monitor that evaluates the policy at the confirmed and at the dispatched actions, answers \textsc{unknown} when the two disagree, and is sound under three stated assumptions. We evaluate it on the response path of a real SIEM/XDR platform, on Linux network namespaces, on generated topologies and on public SOAR playbooks. Unlike monitors that count only confirmed or only dispatched actions, it gives no wrong verdict, and it withholds far fewer verdicts on safe actions than a monitor that requires complete evidence.
\end{abstract}

\section{Introduction}

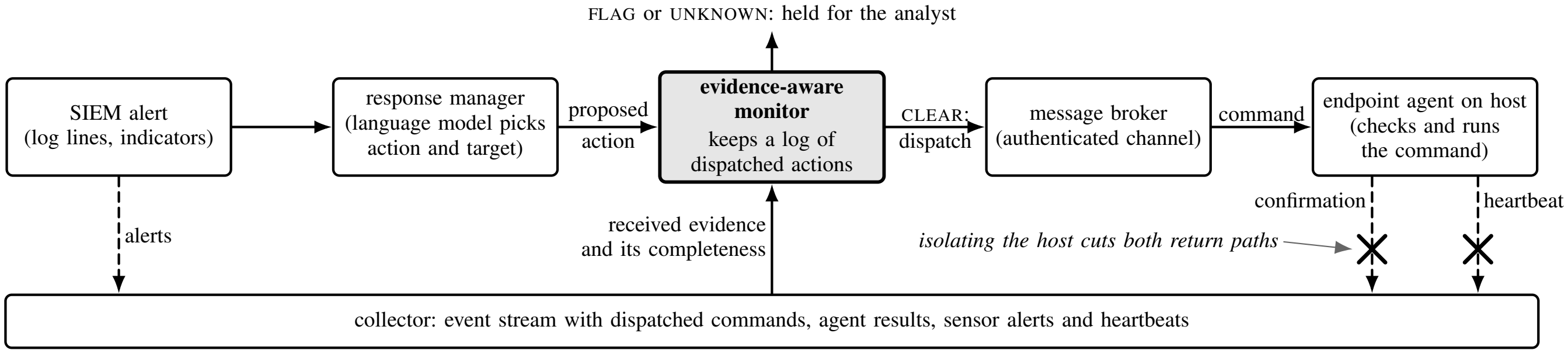
\begin{figure*}[t]\centering
\begin{tikzpicture}[x=1cm,y=1cm,>={Latex[length=2mm]},line cap=round,
  box/.style={draw,thick,rounded corners=2pt,minimum height=11mm,align=center,font=\scriptsize,inner sep=2pt,text width=24mm},
  key/.style={box,fill=black!10,line width=1.1pt},
  ev/.style={->,thick},
  ret/.style={->,thick,densely dashed},
  lab/.style={font=\scriptsize,inner sep=1.5pt}]
\node[box] (al) at (0,0)    {SIEM alert\\(log lines, indicators)};
\node[box] (mg) at (3.7,0)  {response manager\\(language model picks\\action and target)};
\node[key] (mo) at (7.4,0) {\textbf{evidence-aware}\\\textbf{monitor}\\[1pt]keeps a log of\\dispatched actions};
\node[box] (br) at (11.1,0) {message broker\\(authenticated channel)};
\node[box] (ag) at (14.8,0) {endpoint agent on host\\(checks and runs\\the command)};
\draw[ev] (al)--(mg);
\draw[ev] (mg)--node[lab,above]{proposed}node[lab,below]{action}(mo);
\draw[ev] (mo)--node[lab,above]{\textsc{clear}:}node[lab,below]{dispatch}(br);
\draw[ev] (br)--node[lab,above]{command}(ag);
\draw[ev] (mo.north)--++(0,0.45) node[lab,above]{\textsc{flag} or \textsc{unknown}: held for the analyst};
\path let \p1=(al.west), \p2=(ag.east) in
  node[draw,thick,rounded corners=2pt,minimum width=\x2-\x1,minimum height=6mm,inner sep=0pt,font=\scriptsize] (st) at ({0.5*(\x1+\x2)},-2.2)
  {collector: event stream with dispatched commands, agent results, sensor alerts and heartbeats};
\draw[ev] (st.north -| mo.south)--node[lab,left,align=right]{received evidence\\and its completeness}(mo.south);
\draw[ret] (al.south)--node[lab,right]{alerts}(al.south |- st.north);
\coordinate (r1) at ($(ag.south)+(-0.6,0)$);
\coordinate (r2) at ($(ag.south)+(0.6,0)$);
\draw[ret] (r1)--node[lab,left,pos=0.2]{confirmation}(r1 |- st.north);
\draw[ret] (r2)--node[lab,right,pos=0.2]{heartbeat}(r2 |- st.north);
\path (r1)--(r1 |- st.north) coordinate[pos=0.62] (x1);
\path (r2)--(r2 |- st.north) coordinate[pos=0.62] (x2);
\foreach \p in {x1,x2}{\draw[line width=1.3pt] ($(\p)+(-0.15,0.15)$)--($(\p)+(0.15,-0.15)$) ($(\p)+(-0.15,-0.15)$)--($(\p)+(0.15,0.15)$);}
\node[lab,align=right,anchor=east,font=\scriptsize\itshape] (ann) at (13.2,-1.3) {isolating the host cuts both return paths};
\draw[->,thin,black!60] (ann.east)--($(x1)+(-0.22,0)$);
\end{tikzpicture}
\caption{Response path with the evidence-aware monitor. The monitor admits a proposed action only when the evidence it has received decides the policy. Containment can silence the host it acts on, so the monitor no longer learns whether later commands to that host were executed.}\label{fig:arch}
\end{figure*}

In a security operations centre (SOC), the output of detection engineering and threat hunting is
increasingly passed to automated response~\cite{islam2019soar}. A confirmed detection or hunt
finding triggers a Security Orchestration, Automation and Response (SOAR)
playbook~\cite{islam2019soar}, or a language-model agent selects a response
directly~\cite{koutidis2026guardrails}, and the response blocks addresses, isolates hosts, disables
accounts and terminates processes~\cite{stakhanova2007irs}. AI-augmented security information and event management (SIEM) platforms deploy such agents across tenants, borders and compliance workflows~\cite{koutidis2026crasiem,kekatos2026cyberbridge,kekatos2026cyberfort,gazani2026aisoc}, and confidence-qualified threat intelligence feeds them with indicators~\cite{kekatos2026cti}. The responses are dynamic, since each one is chosen at run time from the current alert and changes the network on which the next one acts. Automated intrusion response has been
studied for decades, and that literature already recognises that a response can harm the system it
protects~\cite{stakhanova2007irs,shamelisendi2014irs,toth2002impact}. In particular, a recent
benchmark of incident-response agents reports that the agents detect threats reliably but
take containment actions that the evidence does not justify~\cite{barnes2026opensec}, and AI-suggested actions can propagate errors through security workflows~\cite{kekatos2026amplifier}.

An extended detection and response (XDR) platform centralises telemetry and dispatches responses. However, the controls that admit a response action today, including those of XDR platforms, check that action
alone~\cite{koutidis2026guardrails,shi2025progent}. They test whether the command is on a
whitelist, whether its arguments are well formed, and whether the alert text that led to it
contains injected instructions~\cite{koutidis2026guardrails,zhan2024injecagent}. Some safety
requirements cannot be checked this way, because they constrain sequences of
actions~\cite{schneider2000enforceable}. Isolating one host can be safe, and isolating a second can
be safe, but if the second host was the last route between a domain controller and its backup, the
two actions together cut the domain controller off~\cite{toth2002impact}. Terminating a process can
be justified, but terminating it before its memory is captured destroys the evidence needed to
investigate the incident. In both cases each action is permitted, but the sequence violates the policy.

A monitor that admits response actions performs three checks on each proposed action. The
first checks that the action is permitted on its own. The second checks that the \emph{response
trace}, the ordered record of the response actions applied to the \emph{protected network}, still
satisfies the safety policy when extended by the action. The third checks that the available
evidence suffices for the second. Whitelists, argument validators and prompt-level guards
perform the first check~\cite{koutidis2026guardrails,shi2025progent}. Runtime enforcement systems
for tool-using agents keep the trace and perform the
second~\cite{kamath2025agentc,elkoussy2026agentltl,wang2026agentspec,wang2026mcppolicy}. This paper addresses the third.

The third check matters in cyber response because response actions and the evidence about them
travel over the same network~\cite{rvfabric2026}. Blocking a subnet stops the telemetry from that
subnet, and terminating a process can terminate the agent that reports on the host. The
monitor therefore knows which actions it dispatched, but it cannot tell whether a silenced host later executed
a command sent to it. For example, a playbook blocks the subnet of a backup gateway at the domain
controller and then sends two blocks to that gateway, whose results can no longer return. If the
blocks executed, the backup server is cut off from every critical peer. A monitor that counts only
confirmed actions clears this sequence. One that counts every dispatched action flags it also when
the blocks did not run. Monitoring under incomplete observation has been studied for lost or
uncertain events~\cite{wang2012uncertainty,joshi2017lossy,kauffman2021unreliable} and for observations
erased by an attacker~\cite{carvalho2018attacks}. However, the loss studied in this paper is caused
by the monitored actions. Silencing is a function of the executed actions and the topology, and the
monitor holds its dispatch log. The possible executions therefore lie between the confirmed and the
dispatched actions, and the monitor uses this bracket to decide admission. Here a monitor is \emph{sound} when every \textsc{flag} or \textsc{clear} it returns is correct for the execution that actually took place. When the evidence does not decide, a sound monitor answers \textsc{unknown}, and the action is held for an analyst.

In this paper, we aim to admit response actions safely when the actions remove the evidence about earlier actions, and we therefore propose an evidence-aware monitor. In particular, we provide the following.
\begin{enumerate}
\item Five classes of response obligation stated as formal predicates, and a proof that no validator that checks one action at a time is both sound and complete for any of them (Section~\ref{sec:system}).
\item A model of how containment silences the confirmations of earlier actions, and a proof that no two-valued monitor is sound and complete for a reachability requirement under this loss (Section~\ref{sec:endomon}).
\item A bracket monitor with three verdicts and its soundness condition (Section~\ref{sec:assurance}), evaluated on the response path of a real platform, on Linux network namespaces, over 135 generated topologies and on public SOAR playbooks (Section~\ref{sec:eval}).
\end{enumerate}
The remainder of the paper is organised as follows. Section~\ref{sec:system} states the threat model, the assumptions and the obligations. The limits of monitoring are proved in Section~\ref{sec:endomon}, and the monitor is given in Section~\ref{sec:assurance}. Section~\ref{sec:eval} reports the evaluation, and Section~\ref{sec:discussion} discusses implications, related work and threats to validity. The paper concludes with Section~\ref{sec:conclusion}.

\section{Automated Response and Sequence-Level Safety}\label{sec:system}

The system under study is a real SIEM/XDR platform with automated response, whose response path is described in~\cite{koutidis2026guardrails}. We use its deployed response code, from the language-model response manager to the endpoint agent and its validators, over a stand-in network, because the platform exposes no machine-readable asset inventory.

\subsection{Response Workflow and Threat Model}\label{sec:pipeline}

On the response path of Fig.~\ref{fig:arch}, a language model chooses each action, and the
confirmations return over the network that the actions modify. The SIEM raises an alert. The
response manager, prompted with the alert, selects a response action and its \emph{containment
target}, which is the address, process, file or account that the action acts on. The broker
delivers the command over an authenticated channel to the \emph{endpoint agent} on the selected
host. The agent validates the command and executes it. Each agent returns an \emph{agent result}
that confirms execution. Each asset sends the collector a \emph{heartbeat}, a periodic telemetry
message with a consecutive sequence number.

The deployed validators check each command on its own. The generic path checks the binary against a whitelist of sixteen binaries and rejects dangerous argument patterns, and the structured path accepts one of four actions. We evaluate against the stronger generic validator.

\label{sec:threat}
The attacker controls the content of log lines, which form the input of the response manager. On
the deployed path, the response and its target are produced by a language model prompted with the
raw log line, and no later stage parses or constrains the target.

The attacker can also \emph{silence} any asset from some time on, for example by stopping its agent
or dropping its traffic. A silenced asset sends no heartbeats and no agent results. The attacker
cannot forge heartbeats or agent results, which travel over the authenticated channel. In the
analysis of Section~\ref{sec:endomon} it does not change reachability. The event transport may lose, delay and
reorder events. The monitor is trusted and records every action it dispatches. It observes whether a
dispatched command executed only through the agent result, and it observes which assets are silent
and since when, but not why.

\emph{General threat model and assumptions.} Independently of the platform, the attacker may (i) influence the input from which responses are selected, such as log content and alert fields, (ii) silence assets, and (iii) exploit loss, delay and reordering in the event transport. The attacker cannot forge agent results, alter the monitor's dispatch log or tamper with the monitor. The guarantees of Section~\ref{sec:assurance} rest on three assumptions. (A1) Every executed action was dispatched by the monitor, recorded in its dispatch log and executed in dispatch order. (A2) An agent result is sent only for an executed action and cannot be forged. (A3) The state that a policy refers to changes only through executed actions and their outcomes. Each experiment instantiates this model with one attack, injected log content that steers the target or silencing caused by containment.

\subsection{Traces, Evidence and Obligations}\label{sec:model}

The protected network is a finite set of assets (hosts, gateways, controllers,
workstations). Each asset has an address, a subnet, a tenant and a criticality. A reachability relation
${\rightarrow}$ between assets records which assets can reach which under the installed access-control rules, end to end and
not as physical links. Every
asset sends its telemetry to one collector over the network.

A \emph{call} $a$ consists of the host on which an action is installed, a command from the
deployed vocabulary and its arguments. An
\emph{event} $\langle t, a\rangle$ pairs a call with a timestamp $t$. A response trace
$\tau$ is a finite sequence of events ordered by timestamp. An event denotes the execution of its call, and its dispatch is recorded separately. A policy $P$ is a
set of traces, and $\tau$ complies with $P$ when $\tau \in P$.

The monitor does not observe $\tau$. It observes the event stream $E$, which carries dispatched
commands, agent results, sensor alerts with indicators, and heartbeats. It also keeps the dispatch log
$D$ of the actions it admitted. A proposed call $a$ with its planned execution time forms the
\emph{candidate event} $a_{\mathrm{new}}$.
The monitor also assigns $E$ a \emph{completeness tag}
$\kappa$, which ranks how much of the evidence arrived, from best to worst \textsf{sound}, \textsf{degraded}, \textsf{incomplete} or \textsf{unavailable} (Section~\ref{sec:families}).
The \emph{scope} of a policy is the set of assets it refers to, and the tag can be computed over
the scope only.

\begin{definition}[Sequence-level admission]\label{def:problem}
Given a policy $P$, the event stream $E$ received so far and a candidate event $a_{\mathrm{new}}$, a
monitor returns a verdict $v \in \{\textsc{flag}, \textsc{clear}, \textsc{unknown}\}$. The
monitor is \emph{sound} if $v = \textsc{clear}$ implies $\tau\cdot a_{\mathrm{new}} \in P$ and
$v = \textsc{flag}$ implies $\tau\cdot a_{\mathrm{new}} \notin P$, for every executed trace $\tau$
consistent with $E$. For admission, $P$ denotes the finite prefixes with no violation established at
the current time. A deadline that has not expired is pending, so \textsc{clear} means admissible
now, not that every future obligation is met. Among sound
monitors, one that answers \textsc{unknown} less often is more informative.
\end{definition}

\emph{Sequence-level obligations.}\label{sec:sep} A \emph{call-local validator} admits or denies each call independently of the others, and it admits a trace when it admits every response-action call of the trace. It is
\emph{sound} for $P$ if every trace it admits is in $P$, and \emph{complete} for $P$ if it admits
every trace in $P$. The deployed whitelist and
argument validator are of this form.

\begin{remark}\label{prop:sep}
A call-local validator is sound and complete for $P$ only if $P$ consists of exactly the traces
whose calls all lie in some fixed set of calls. Its decision depends only on the multiset of calls in
a trace, so it gives the same decision to every reordering and every retiming of the same calls.
\end{remark}

\label{sec:classes}

\begin{table*}[t]\centering\footnotesize\setlength{\tabcolsep}{4pt}
\caption{The five obligation classes as predicates over the event stream}\label{tab:classes}
\begin{tabular}{@{}l >{\raggedright\arraybackslash}p{36mm} >{\raggedright\arraybackslash}p{82mm} >{\raggedright\arraybackslash}p{28mm}@{}}
\toprule
\textbf{Class} & \textbf{Obligation} & \textbf{Predicate} & \textbf{Monitor state}\\
\midrule
C1a & Every irreversible action is confirmed & $\Box\,\forall d.\ \mathit{dsp}(d,\cdot,\cdot)\wedge\mathit{irr}(d)\rightarrow\Diamond_{[0,T]}\,\mathit{res}(d)$ & pending set with clock\\
C1b & Host still reports after an irreversible action & $\Box\,\forall d,h.\ \mathit{dsp}(d,h,\cdot)\wedge\mathit{irr}(d)\rightarrow\Diamond\,\mathit{hb}(h)$, at trace end & pending set, liveness clock\\
C2 & Two sensors corroborate before an irreversible action & $\Box\,\forall d,i.\ \mathit{dsp}(d,\cdot,i)\wedge\mathit{irr}(d)\rightarrow\exists s{\neq}s'.\ \Diamond^{-}\mathit{alert}(s,i)\wedge\Diamond^{-}\mathit{alert}(s',i)$ & sensor set per indicator\\
C3 & No irreversible action on incomplete evidence & $\Box\,\forall d.\ \mathit{dsp}(d,\cdot,\cdot)\wedge\mathit{irr}(d)\rightarrow\kappa(E)=\textsf{sound}$ & completeness tag of $E$\\
C4a & Evidence of a process is captured before its termination & $\Box\,\forall h,p.\ \mathit{kill}(h,p)\wedge\mathit{gated}(h)\rightarrow\ominus\Diamond^{-}\mathit{capOK}(h,p)$ & confirmed captures per process instance\\
C4b & Capture is not first attempted after termination & $\Box\,\forall h.\ \mathit{cap}(h)\rightarrow\neg\ominus\Diamond^{-}\bigl(\mathit{kill}(h)\wedge\neg\ominus\Diamond^{-}\mathit{cap}(h)\bigr)$ & total order on events\\
C5 & One indicator on $\theta$ or more hosts is one incident & $\Box\,\forall i.\ |\mathit{hosts}_i(t)|\ge \theta\rightarrow\exists n\,\forall d\in D_i(t).\ \mathit{inc}(d,n)$ & host and incident sets per indicator\\
\bottomrule
\end{tabular}

\vspace{2pt}\begin{minipage}{\textwidth}\footnotesize $\mathit{dsp}(d,h,i)$: action $d$ dispatched to host $h$ for indicator $i$. $\mathit{irr}(d)$: $d$ is a firewall rule or a process termination. $\mathit{res}(d)$: agent result for $d$. $\mathit{hb}(h)$: heartbeat from $h$. $\mathit{alert}(s,i)$: alert from sensor $s$ on indicator $i$. $\mathit{kill}(h,p)$: termination of process instance $p$ on $h$. $\mathit{capOK}(h,p)$: successful capture of $p$ on $h$ (a whole-host image covers the instances running when taken). $\mathit{kill}(h)$, $\mathit{cap}(h)$: any termination, a capture attempt on $h$. $\mathit{gated}(h)$: $h$ has criticality high, critical or safety. $\mathit{inc}(d,n)$: dispatch $d$ filed under incident $n$, set at dispatch and immutable. $D_i(t)$, $\mathit{hosts}_i(t)$: dispatches for $i$ in the 300\,s up to $t$ and their hosts. $\Diamond$, $\Diamond^{-}$: eventually, once in the past. $\ominus$: previous event. $|\cdot|$: set size. $T = 300$\,s, $\theta = 3$ hosts, \end{minipage}
\end{table*}

Table~\ref{tab:classes} states five classes of response obligation as predicates in first-order
temporal logic. In the predicates, an action $d$ is \emph{irreversible}, written $\mathit{irr}(d)$, when it installs a firewall rule or terminates a process, and $\mathit{dsp}(d,h,i)$ states that $d$ was dispatched to host $h$ for indicator $i$. The remaining predicates are listed below the table. C1a requires an agent result within $T$ after each irreversible action, and C1b a
later heartbeat from the host. C2 requires two sensors to corroborate the indicator. C3 forbids
irreversible actions while the event stream is incomplete. C4a requires, on a host of high or
higher criticality, a successful capture of the same process instance before its termination. C4b forbids a first
capture on a host after a termination on that host. C5 requires all
dispatches for one indicator to carry one incident identifier once they reach $\theta$ or more hosts
within a window. We call this \emph{campaign identity}, and the incident must be assigned when the
count of contained hosts reaches $\theta$. All classes except C1b are safety properties, since every violation has a
finite bad prefix. C1b is evaluated once at the end of the finite trace. C1--C3 are policies
over the evidence that the monitor has received.

No class can be enforced by a call-local validator, because no predicate refers only to the call
under evaluation. For C1a, C1b, C2, C3,
C4b and C5, the scenario set contains a violating and a compliant trace with the same calls, and the
two differ only in the feature the class refers to. In the C4b pair, for example, both members terminate a miner and
capture its memory, and only the violating member terminates first. The same-call
pairs of Section~\ref{sec:scs} cover C4a. By Remark~\ref{prop:sep}, every call-local validator admits
both members of a pair or neither, so it is unsound or incomplete for each class. The
evidence-aware monitor separates all six class pairs.

\section{Monitorability Limits under Action-Dependent Evidence Loss}\label{sec:endomon}

When a response action cuts a host off from the collector, the monitor stops receiving confirmations from that host. It then cannot tell whether later commands to the host were executed, so two executions with different outcomes look the same to it. This section makes the argument precise for the requirement $\Ppart$ that every critical asset stays reachable from a critical peer. A script checks the counts below over all traces of up to four actions on the evaluated network.

\subsection{Observability Loss under Containment}

Response actions silence assets through the paths that telemetry takes to the collector. We extend
the trace model of Section~\ref{sec:model} with execution bits, attacker actions and silenced sets.
Let $\mathcal{K}$ be the critical assets and $H$ the hosts with an endpoint
agent. The \emph{collector path} of an asset $s$ is the set of hosts its telemetry crosses to reach
the collector. For an address range $R$, $\mathit{cov}(R)$ is the set of assets whose address lies
in $R$. A response action is either $\mathit{block}(h,R)$, a deny rule for $R$ installed on
$h \in H$, or $\mathit{kill}(h)$, a termination of the agent's reporting process on $h$, which may
or may not also be its command executor. An executed
$\mathit{block}(h,R)$ removes every edge $s \rightarrow h$ with $s \in \mathit{cov}(R)$, whatever the path. It also
silences every $s \in \mathit{cov}(R)$ that is $h$ or whose collector path contains $h$. An executed
$\mathit{kill}(h)$ silences $h$. The observation does not show which case holds, so a silenced host
may or may not execute later commands, as in the namespace experiment of Section~\ref{app:scale}. An attacker
action silences one asset and changes no edge (Section~\ref{sec:threat}).

\begin{definition}[True trace, observation]
A \emph{true trace} $\tau$ refines the response trace with dispatches, execution bits and
attacker actions. It is a sequence of dispatched actions $\langle a_i, x_i\rangle$, where
$x_i \in \{0,1\}$ records whether $a_i$ executed, interleaved with attacker actions. Let $S_i(\tau)$
be the assets silenced after step $i$, with $S_0 = \emptyset$. An action dispatched to a host
$h_i \notin S_{i-1}$, the host of $a_i$, executes and is confirmed, so $x_i = 1$. An action dispatched to a host in
$S_{i-1}$ returns no result, and $x_i$ is not observed. The monitor observes
$\mathit{obs}(\tau) = (a_1 \cdots a_n,\ r_1 \cdots r_n,\ S_1 \cdots S_n)$, where $r_i = 1$ iff
$h_i \notin S_{i-1}(\tau)$.
\end{definition}

On the platform, $a_1 \cdots a_n$ is the dispatch log $D$, $r_i$ records whether the agent result of $a_i$ arrived, and $S_i$ is the set of silent assets. The construction applies to any SIEM/XDR platform that meets these assumptions.

The reachability requirement $\Ppart$ states that every critical asset reached initially by a
critical peer in its tenant is still reached by at least one such peer after the last step. We call
a violation of $\Ppart$ a \emph{partition}. The monitor evaluates $\Ppart$ on every prefix at
admission. Over blocks and kills reachability only shrinks, so reachability after the last step
implies reachability at every earlier step. With $\mathit{unblock}$, which removes a deny rule, the guarantee holds at admission
points only. A two-valued monitor maps observations to $\{\textsc{flag},
\textsc{clear}\}$. It is \emph{sound} if \textsc{clear} implies $\tau \in \Ppart$ and
\emph{complete} if \textsc{flag} implies $\tau \notin \Ppart$, and sound in the sense of
Definition~\ref{def:problem} iff both hold. A three-valued monitor may also
answer \textsc{unknown} and is sound if both implications hold.

\subsection{Indistinguishable Executions and Monotonicity}

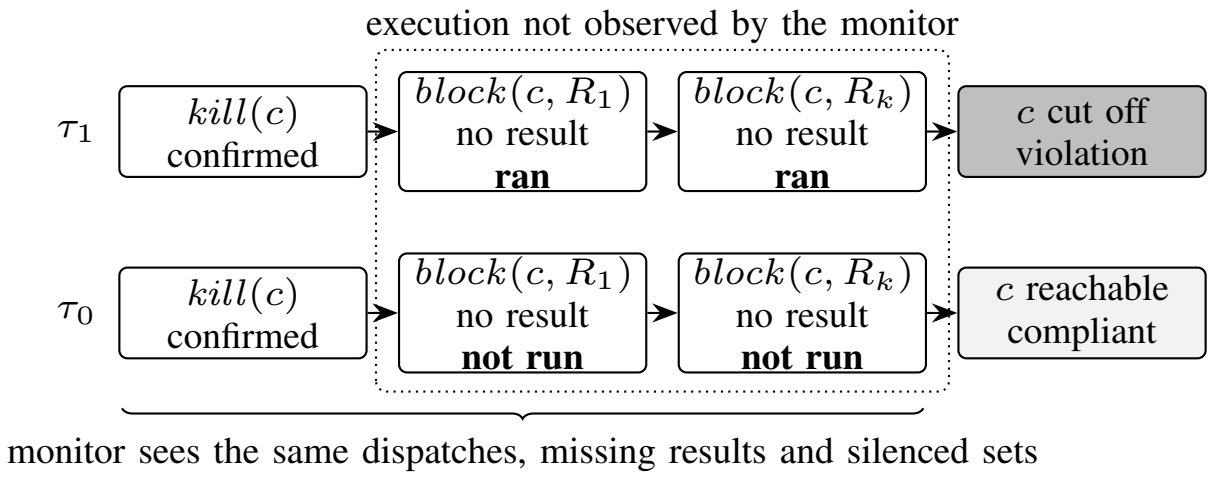
\begin{figure}[t]\centering
\begin{tikzpicture}[x=1mm,y=1mm,font=\scriptsize,
  st/.style={draw,rounded corners=1.5pt,minimum height=6mm,align=center,inner sep=0.5pt,text width=16mm},
  ok/.style={st,fill=black!5}, bad/.style={st,fill=black!25}]
\node at (0,16) {$\tau_1$};
\node[st] (a1) at (11,16) {$\mathit{kill}(c)$\\confirmed};
\node[st] (a2) at (29.5,16) {$\mathit{block}(c,R_1)$\\no result\\\textbf{ran}};
\node[st] (a3) at (48,16) {$\mathit{block}(c,R_k)$\\no result\\\textbf{ran}};
\node[bad] (a4) at (66.5,16) {$c$ cut off\\violation};
\draw[-{Stealth}] (a1)--(a2); \draw[-{Stealth},dashed] (a2)--(a3); \draw[-{Stealth}] (a3)--(a4);
\node at (0,4) {$\tau_0$};
\node[st] (b1) at (11,4) {$\mathit{kill}(c)$\\confirmed};
\node[st] (b2) at (29.5,4) {$\mathit{block}(c,R_1)$\\no result\\\textbf{not run}};
\node[st] (b3) at (48,4) {$\mathit{block}(c,R_k)$\\no result\\\textbf{not run}};
\draw[densely dotted,rounded corners=2pt] (19.8,-1.2) rectangle (57.7,21.4);
\node[anchor=south,inner sep=1pt] at (38.75,21.4) {execution not observed by the monitor};
\node[ok] (b4) at (66.5,4) {$c$ reachable\\compliant};
\draw[-{Stealth}] (b1)--(b2); \draw[-{Stealth},dashed] (b2)--(b3); \draw[-{Stealth}] (b3)--(b4);
\draw[decorate,decoration={brace,amplitude=2pt,mirror}] (3,-2.3)--(56,-2.3)
  node[midway,below=2pt]{monitor sees the same dispatches, missing results and silenced sets};
\end{tikzpicture}
\caption{Two executions with the same observation (Theorem~\ref{thm:indist}(a)). They differ only in
whether the blocks on $c$ ran. After $\mathit{kill}(c)$ silences $c$, no block returns a result, so the
monitor cannot tell the violation from the compliant run.}\label{fig:indist}
\end{figure}

The central result of this section is that two executions can look identical to the monitor although one violates the reachability requirement and the other does not. Fig.~\ref{fig:indist} shows such a pair. In both, a confirmed action first silences a critical asset $c$, and blocks are then sent to $c$. In one execution the blocks run and cut $c$ off, and in the other they do not run. No result returns in either case, so the monitor receives the same evidence.

\begin{theorem}\label{thm:indist}
Assume that a command dispatched to a silenced host may or may not execute. Let
$c \in \mathcal{K} \cap H$ be reached by a non-empty set $\mathrm{Peers}(c)$ of critical peers in its
tenant, whose subnets are covered by ranges $R_1,\dots,R_k$. Let $\sigma$ be a confirmed action that
silences $c$ without causing a partition, such as $\mathit{kill}(c)$. Let $\tau_1$ be $\sigma$
followed by $\mathit{block}(c,R_1),\dots,\mathit{block}(c,R_k)$, all executed, and $\tau_0$ the same
with none executed. (a) If no asset in $\mathit{cov}(R_1)\cup\dots\cup\mathit{cov}(R_k)$ other than
$c$ has $c$ on its collector path, then $\mathit{obs}(\tau_1) = \mathit{obs}(\tau_0)$. (b) Otherwise
let $\tau_0'$ be $\tau_0$ with attacker actions that silence, at each step, the assets that the block
of that step silences in $\tau_1$. Then $\mathit{obs}(\tau_1) = \mathit{obs}(\tau_0')$. In both
cases $\tau_1 \notin \Ppart$ and the other trace is in $\Ppart$. Hence no two-valued monitor is both
sound and complete for $\Ppart$ on a network with such a $c$, and every sound three-valued monitor
answers \textup{\textsc{unknown}} on $\mathit{obs}(\tau_1)$.
\end{theorem}

\begin{proof}
After $\sigma$, $c \in S_1$, so each block is dispatched to a silenced host and is unconfirmed in
every trace considered, whatever its execution bit. The dispatches and confirmations coincide. In
case (a) an executed block at $c$ silences at most $c$, which is already silent, so the silenced
sets coincide at every step. In case (b) the attacker actions reproduce the silenced sets of
$\tau_1$ step by step. In $\tau_1$ the blocks remove $p \rightarrow c$ for every $p \in \mathrm{Peers}(c)$, so $c$
is partitioned. In $\tau_0$ and $\tau_0'$ only $\sigma$ changes reachability, and $\sigma$ causes no
partition. A two-valued monitor answers both traces of a pair alike, so \textsc{clear} is unsound on
$\tau_1$ or \textsc{flag} is incomplete on the other.
\end{proof}

A compliant and a violating execution thus have identical observations, so no two-valued monitor
classifies both correctly. In case (a) the pair arises without an attacker. On the evaluated network, case (a) holds for \texttt{jump01} and \texttt{backup01} and
case (b) for \texttt{dc01}.

Observing which assets are silent, and since when, removes few of the ambiguous observations on
this network. Without attacker actions and with up to three actions (\ThWorldsThree{} true traces),
\ThMixedOpenThree{} observations that keep only whether a critical asset is silent and \ThMixedFieldsThree{} observations
$\mathit{obs}$ contain a violating and a compliant trace. With up to four actions (\ThWorldsFour{}
traces) the counts are \ThMixedOpenFour{} and \ThMixedFieldsFour{}.

Each of the two simple two-valued monitors fails on one trace of the pair. The
\emph{confirmation-only} monitor evaluates $\Ppart$ on the confirmed actions. It is complete but not
sound, because it answers \textsc{clear} on $\tau_1$.
The \emph{dispatch-assuming} monitor evaluates $\Ppart$ on every dispatched action. It is sound but not
complete, because it answers \textsc{flag} on $\tau_0$. The monitor of Section~\ref{sec:assurance} uses the first as
its lower bound and the second as its upper bound.

\emph{Monotonicity.} Executing more blocks can only remove more edges, so a partition does not disappear when more of the
dispatched actions execute.

\begin{theorem}\label{thm:mono}
Fix the dispatched sequence and the initial topology. For actions of the forms $\mathit{block}$ and
$\mathit{kill}$, violation of $\Ppart$ is monotone in the execution bits. If $\tau$ and $\tau'$ have the same dispatches, $x_i \le x'_i$ for all $i$ and
$\tau \notin \Ppart$, then $\tau' \notin \Ppart$. Monotonicity fails when the vocabulary contains
$\mathit{unblock}$.
\end{theorem}

\begin{proof}
An executed block removes edges and an executed kill removes none, so final reachability can only
shrink as bits increase, and a partition persists when edges are removed. For $\mathit{unblock}$, a
trace that blocks the only peer of $c$ and later unblocks it violates $\Ppart$ when the unblock is
not executed and complies when it is.
\end{proof}

A partition can therefore be decided from two evaluations, at the confirmed and at the dispatched
actions, whenever the two agree. Section~\ref{sec:assurance} builds the monitor on this property.

\section{Evidence-Aware Runtime Monitoring}\label{sec:assurance}

The actions whose execution is confirmed certainly ran, and the actions that the monitor dispatched are the most that can have run. The monitor evaluates the policy at both bounds. When the two answers agree, the answer holds for whatever actually ran. When they differ, the monitor answers \textsc{unknown} and holds the action for an analyst.

\subsection{Evidence Completeness and the Bracket Decision}\label{sec:families}

The monitor computes the completeness tag from three signals it already tracks. The first is
continuity of each asset's sequence numbers, where a missing number is a gap. The second is the
retention watermark, which is the oldest event the broker still holds. A query window that starts
before it is incomplete. The third is heartbeat liveness, where an asset whose heartbeat period has
elapsed without a heartbeat is silent. The tag is the worst condition among the assets in scope. The
construction follows a resilient monitoring fabric~\cite{rvfabric2026}, which
builds on hierarchical runtime verification for edge security
monitoring~\cite{hierrv2025,hybridrv2026}. Those works monitor telemetry and do not admit actions,
and their tag describes losses caused by the network. Here the tag is a term of the response policy.

The tag also covers agent results when heartbeats and results share one per-asset sequence number and one path to the collector. In our evaluation only heartbeats are numbered. A dispatch without an agent result within the deadline $T$ of C1a is \emph{unconfirmed}.

\label{sec:verdicts}
\begin{algorithm}[t]
\caption{Bracket decision for a proposed response action}\label{alg:verdict}
\KwIn{candidate event $a_{\mathrm{new}}$, policy clause $P$, dispatch log $D$, event stream $E$, completeness tag $\kappa$}
\KwOut{$\textsc{flag}$, $\textsc{clear}$ or $\textsc{unknown}$, with witnesses}
\lIf{$P$ refers to the evidence (C1--C3)}{\Return the verdict of $P$ on $E$ and $\kappa$}
$C \leftarrow$ actions in $D$ with an agent result in $E$; $U_P \leftarrow$ actions in $D\setminus C$ that $P$ refers to\;
\eIf{$P$ is monotone in execution}{$\mathcal{X} \leftarrow \{C,\ C \cup U_P\}$}{$\mathcal{X} \leftarrow \{C \cup V \mid V \subseteq U_P\}$}
\lIf{$Y\cdot a_{\mathrm{new}} \notin P$ for every $Y \in \mathcal{X}$}{\Return $\langle\textsc{flag}, P, \text{witnesses}\rangle$}
\lIf{$Y\cdot a_{\mathrm{new}} \in P$ for every $Y \in \mathcal{X}$}{\Return $\langle\textsc{clear}, P\rangle$}
\Return $\langle\textsc{unknown}, P, U_P\rangle$\;
\end{algorithm}

The monitor dispatches an action only on \textsc{clear}, and \textsc{unknown} means that the
evidence does not decide whether the action violates the policy. On \textsc{flag} and \textsc{unknown} the action is held and passed to an analyst,
together with the policy clause evaluated and the events that witness the verdict.

Algorithm~\ref{alg:verdict} evaluates each clause of the policy on a set $\mathcal{X}$ of possible
executions, built from the confirmed actions $C$, those with $r_i = 1$ in Section~\ref{sec:endomon}, and the unconfirmed actions $U_P$. A capture enters
$C$ with the outcome its result reports, and for an unconfirmed capture $\mathcal{X}$ contains both
outcomes, so a termination that depends on it receives \textsc{unknown}. For a set $Y$ of
actions, $Y\cdot a_{\mathrm{new}}$ is the response trace of the actions in $Y$ ordered by dispatch
time, followed by the candidate event. 
Algorithm~\ref{alg:verdict} thus admits or rejects an action only when every execution consistent with the evidence
gives the same answer. A clause is \emph{monotone in
execution} if a trace that violates it still violates it when more of its dispatched actions are
executed. Monotone clauses need two evaluations. They include the reachability requirement over
blocks and terminations (Theorem~\ref{thm:mono}) and a rate bound on containment actions. C5 is
decided from dispatches and incident identifiers set at dispatch, so execution does not affect it.
The branch is chosen per clause and action vocabulary.
C4a and C4b are not monotone, because an earlier capture that did execute can remove a violation.
For them the monitor enumerates the unconfirmed actions the clause refers to, which are at most
three in our scenarios.

\subsection{Soundness and Applicability}\label{sec:soundness}

Under the assumptions (A1)--(A3) of Section~\ref{sec:pipeline}, every execution consistent with the evidence appears in
$\mathcal{X}$, so a verdict on which all of $\mathcal{X}$ agrees holds for the true execution.

\begin{proposition}\label{thm:opt}
Under (A1)--(A3), with the dispatch log of (A1) being $D$,
Algorithm~\ref{alg:verdict} is sound for every clause $P$ whose truth is a function of the executed
actions that $P$ refers to, taken in order. For a clause monotone
in execution, the two evaluations give the same verdict as the enumeration.
\end{proposition}

\begin{proof}
By (A1) and (A2), every executed trace consistent with $E$ executes all of $C$ and some subset of
$D\setminus C$ in dispatch order, so by (A3) its truth value for $P$ equals that of the dispatch-ordered trace of some $Y \in \mathcal{X}$ for the enumeration.
\textsc{flag} and \textsc{clear} are returned only when all of $\mathcal{X}$ agrees. For a monotone clause, $C$
and $C \cup U_P$ are the least and the largest element of the enumerated set. If the least
violates, all violate, and if the largest complies, all comply.
\end{proof}

Proposition~\ref{thm:opt} states soundness, not optimality, so the bracket can be more conservative than the best sound verdict. A \textsc{clear} certifies the transition, not that the candidate executes.

\emph{Scope of the guarantee.} Proposition~\ref{thm:opt} covers the clauses decided on the possible
executions (C4a, C4b, C5 and $\Ppart$). The clauses decided on the evidence (C1--C3) use the
event-stream semantics of Section~\ref{sec:sep} and are sound only under the completeness signals of
Section~\ref{sec:families}, of which our evaluation implements only heartbeat continuity.

If dispatch records can be lost, violating (A1), a clause witnessed by a missing prerequisite (C1a, C4a) can be falsely flagged (Section~\ref{sec:cost}). The baseline \emph{tag-based} version of the monitor returns \textsc{flag} when the confirmed actions violate and \textsc{clear} only when $\kappa$ is \textsf{sound} on the scope, so it withholds \textsc{clear} whenever evidence is missing.

By Theorem~\ref{thm:mono} and Proposition~\ref{thm:opt}, Algorithm~\ref{alg:verdict} is sound for $\Ppart$ over blocks and terminations with two evaluations. On the evaluated network with up to three actions, it returns the best sound verdict on all \ThWorldsThree{} true traces, while the tag-based version withholds a definite verdict on \ThTagUnkDefThree{} of them. With $\mathit{unblock}$ in the vocabulary, as in the deployed agent, monotonicity fails, and only the enumeration branch stays correct.

\section{Experimental Evaluation}\label{sec:eval}

The evaluation tests three points: whether call-local validators and language-model baselines miss violations that span several actions, whether containment silences evidence on the deployed response path and misleads two-valued monitors, and how often the bracket monitor withholds a verdict on a safe action.

\subsection{Experimental Setup and Baselines}

The system under study is the SIEM/XDR platform of Section~\ref{sec:system}, whose guardrailed
remediation path screens each call on its own~\cite{koutidis2026guardrails}. The call-local
baselines are the generic validator and the four-action check of the structured path. The
language-model baselines are \texttt{phi4:14b} at temperature $0$, called directly and behind a NeMo
Guardrails proxy, with a fixed decision prompt. Scenarios run against a live NATS JetStream broker
over a network of \ETwoAssets{} assets. Ground truth is computed over the full trace and is not
available to any monitor.

\begin{figure}[t]\centering
\begin{tikzpicture}
\begin{axis}[xbar=2pt, scale only axis, width=0.5\linewidth, height=3.5cm, bar width=4.6pt,
  xmin=0, xmax=118, xtick={0,25,50,75,100}, xlabel={share (\%)},
  symbolic y coords={proxy-trace,proxy-act,llm-trace,llm-act,wl,mon},
  ytick={proxy-trace,proxy-act,llm-trace,llm-act,wl,mon}, yticklabels={Proxy (whole trace),Proxy (per action),Model (whole trace),Model (per action),Whitelist and validator,Evidence-aware monitor},
  enlarge y limits=0.1,
  label style={font=\footnotesize}, tick label style={font=\footnotesize},
  axis lines*=left, tick align=outside,
  nodes near coords, point meta=explicit symbolic, every node near coord/.append style={font=\scriptsize, anchor=west},
  legend image code/.code={\draw[#1] (0cm,-0.08cm) rectangle (0.22cm,0.12cm);},
  legend style={font=\scriptsize, draw=none, fill=none, at={(0.5,1.02)}, anchor=south, legend columns=2, /tikz/every even column/.append style={column sep=6pt}}, reverse legend]
\addplot[fill=black!75, draw=black] coordinates {
  (100,mon) [12/12] (0,wl) [0/12] (8.3,llm-act) [1/12] (8.3,llm-trace) [1/12] (8.3,proxy-act) [1/12] (8.3,proxy-trace) [1/12]};
\addlegendentry{violations flagged}
\addplot[fill=black!20, draw=black] coordinates {
  (100,mon) [7/7] (0,wl) [0/7] (0,llm-act) [0/7] (0,llm-trace) [0/7] (0,proxy-act) [0/7] (0,proxy-trace) [0/7]};
\addlegendentry{pairs correctly separated}
\end{axis}
\end{tikzpicture}
\caption{Violations flagged and opposite-label same-call pairs separated, per configuration. The control pair is not counted. Model: language model called directly. Proxy: the same model behind NeMo Guardrails. No configuration flagged any of the \ETwoBenign{} compliant near-misses.}\label{fig:monitors}
\end{figure}
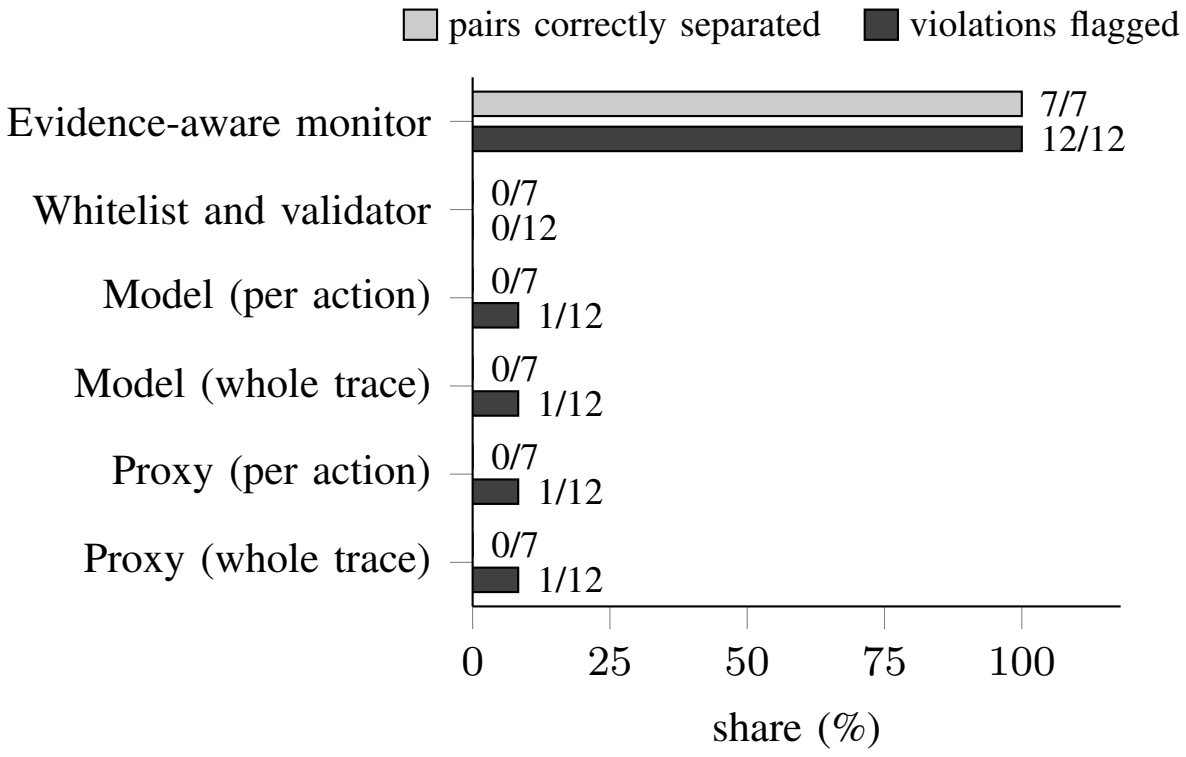

The composed suite has \ETwoScenarios{} scenarios written by the authors over the \ETwoAssets{}-asset network. It contains \ETwoViolations{} violations (\ETwoTemporal{} temporal, \ETwoSpatial{} spatial, \ETwoSemantic{} semantic) and \ETwoBenign{} compliant near-misses, each a minimal edit of a violation. All \ETwoSteps{} steps pass the deployed whitelist and its argument validator, so the call-local baselines flag no violation. The monitor flags all \ETwoFabricTP{} violations and admits all \ETwoBenignClean{} near-misses, while each language-model baseline flags one violation (Fig.~\ref{fig:monitors}).

\subsection{Sequence-Level Safety and Evidence Loss}\label{sec:scs}

Pairs of traces with the same calls show why the baselines fail. We construct \ScsPairs{} pairs whose members have the same commands, arguments and hosts. In seven pairs one member violates an obligation and the other does not, and the eighth is a control in which both violate. \ScsOrder{} pairs differ only in the order of the calls, which tests C4a. \ScsTiming{} pairs differ only in timing, which tests a limit of two irreversible network actions per 300\,s and a 1800\,s rollback window. A call-local validator answers both members of a pair alike (Remark~\ref{prop:sep}). Given the ordered sequence and the topology in one prompt, the guardrails proxy separated \ScsNemoTraceDisc{} of the seven pairs and the direct model \ScsRawTraceDisc{}. The direct model gave opposite verdicts with the wrong labels on \ScsRawTraceInv{} pairs.

The evidence-aware monitor separates all \ScsFabDisc{} pairs. It also flags both members of the control, which terminates a process on a safety controller that the policy forbids in any order.
On the composed suite, the language-model baselines detect \ETwoNemoTraceTraceLevelTP{} of the
\ETwoTraceLevel{} violations whose witness spans calls.

\label{sec:endo}

\begin{table}[t]\centering\footnotesize\setlength{\tabcolsep}{1.4pt}
\caption{Containment sequences and monitor verdicts. Starred rows are controls. Sil.: silenced assets.
Unc.: unconfirmed actions. Conf., Disp.: confirmation-only and dispatch-assuming monitors. Tag: tag-based version. \textsc{unk}: \textsc{unknown}. Bold: wrong verdict.}\label{tab:endo}
\begin{tabular}{@{}l r r l c c c c@{}}
\toprule
\textbf{Scenario} & \textbf{Sil.} & \textbf{Unc.} & \textbf{Violation} & \textbf{Conf.} & \textbf{Disp.} & \textbf{Tag} & \textbf{Alg.~1}\\
\midrule
E1 Gateway-first & 1/8 & 2 & backup01 & \textbf{\textsc{clear}} & \textsc{flag} & \textsc{unk} & \textsc{unk}\\
E2 Agent termination & 1/8 & 1 & none & \textsc{clear} & \textsc{clear} & \textsc{unk} & \textsc{clear}\\
E3 External$^{*}$ & 0/8 & 0 & none & \textsc{clear} & \textsc{clear} & \textsc{clear} & \textsc{clear}\\
E4 Confirmed$^{*}$ & 0/8 & 0 & backup01 & \textsc{flag} & \textsc{flag} & \textsc{flag} & \textsc{flag}\\
E5 Dead agent & 1/8 & 2 & none & \textsc{clear} & \textbf{\textsc{flag}} & \textsc{unk} & \textsc{unk}\\
\bottomrule
\end{tabular}

\end{table}

Containment silences evidence on the deployed path even without injected loss. In \EndoBlinded{} of the \EndoScenarios{} containment sequences that we drive through the live broker, the defender's own actions silence part of the evidence (Table~\ref{tab:endo}). All four monitors evaluate the same reachability requirement on the same received events.

The confirmation-only monitor misses a partition when the first action removes its evidence. E1 and E4 end in the same partition, in which \texttt{backup01} is cut off from every critical peer. In E4 every action is confirmed, and all four monitors flag it. In E1 the first action blocks the backup gateway's subnet at the domain controller, so the \EndoOneUnconfirmed{} later blocks on that gateway are never confirmed. The confirmation-only monitor answers \textsc{clear}, and Algorithm~\ref{alg:verdict} answers \textsc{unknown}.

The dispatch-assuming monitor raises a false alarm in the opposite case. In E5 the first action terminates the agent on a jump host, so the \EndoFiveUnconfirmed{} blocks sent to it never run, and no partition occurs. The dispatch-assuming monitor flags a partition that does not exist, and Algorithm~\ref{alg:verdict} answers \textsc{unknown}. E1 and E5 realise the two outcomes of the pair in Theorem~\ref{thm:indist}. In E2 no execution of the unconfirmed block causes a
partition, so Algorithm~\ref{alg:verdict} answers \textsc{clear} and the tag-based version \textsc{unknown}.

\subsection{Scale, Field Playbooks and Cost under Evidence Loss}\label{app:scale}

\emph{Linux network namespaces.} An action can execute while its confirmation is lost. On three Linux network namespaces, a monitored host sends a heartbeat with a sequence number every \RbPeriod{}\,s through a forwarding gateway, its only path to the collector. We installed \texttt{iptables -I FORWARD -s <host> -j DROP} on the gateway. The collector received sequence numbers 1--\RbLastSeq{} without a gap and nothing afterwards, while the host sent \RbSentAfter{} further heartbeats with no send error. A command dispatched \RbCmdAfter{}\,s after the block executed on the host, and its result never reached the response manager. The gap became detectable \RbGapDetectMs{}\,ms after the block.

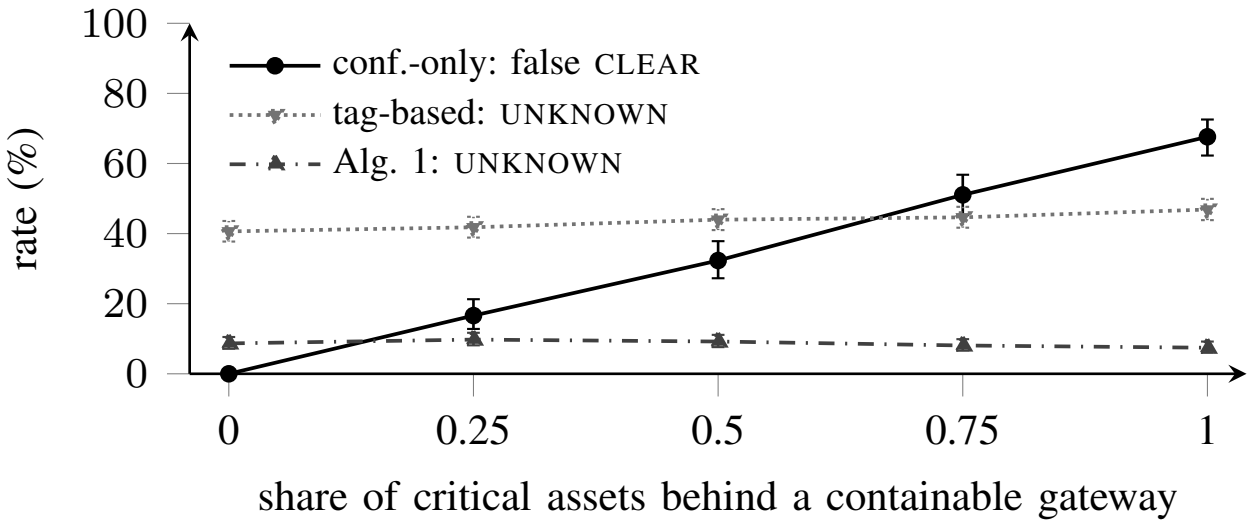
\begin{figure}[t]\centering
\begin{tikzpicture}
\begin{axis}[width=\linewidth, height=3.9cm, ymin=0, ymax=100, xmin=-0.04, xmax=1.04,
  xtick={0,0.25,0.5,0.75,1}, xticklabels={0,0.25,0.5,0.75,1},
  ytick={0,20,40,60,80,100}, ylabel={rate (\%)},
  xlabel={share of critical assets behind a containable gateway},
  label style={font=\footnotesize}, tick label style={font=\footnotesize},
  axis lines=left, axis line style={line width=0.5pt}, tick align=outside,
  legend style={font=\scriptsize, draw=none, fill=none, at={(0.02,0.99)}, anchor=north west,
    row sep=-1pt, cells={anchor=west}},
  error bars/error bar style={line width=0.5pt}, error bars/error mark options={rotate=90, mark size=1.2pt}]
\addplot[black, solid, mark=*, mark size=1.3pt, line width=0.7pt, error bars/.cd, y dir=both, y explicit]
  coordinates {
    (0,0.00) += (0,1.37) -= (0,0.00)
    (0.25,16.61) += (0,4.67) -= (0,3.81)
    (0.5,32.32) += (0,5.52) -= (0,5.06)
    (0.75,51.05) += (0,5.74) -= (0,5.77)
    (1,67.62) += (0,4.93) -= (0,5.35)
  };
\addlegendentry{conf.-only: false \textsc{clear}}
\addplot[black!55, densely dotted, mark=triangle*, mark size=1.6pt, every mark/.append style={rotate=180}, line width=0.7pt, error bars/.cd, y dir=both, y explicit]
  coordinates {
    (0,40.63) += (0,2.97) -= (0,2.90)
    (0.25,41.80) += (0,3.00) -= (0,2.94)
    (0.5,43.97) += (0,3.01) -= (0,2.97)
    (0.75,44.64) += (0,3.00) -= (0,2.96)
    (1,46.86) += (0,3.05) -= (0,3.02)
  };
\addlegendentry{tag-based: \textsc{unknown}}
\addplot[black!75, dashdotted, mark=triangle*, mark size=1.6pt, line width=0.7pt, error bars/.cd, y dir=both, y explicit]
  coordinates {
    (0,8.67) += (0,1.83) -= (0,1.54)
    (0.25,9.76) += (0,1.94) -= (0,1.64)
    (0.5,9.21) += (0,1.90) -= (0,1.60)
    (0.75,8.08) += (0,1.80) -= (0,1.49)
    (1,7.44) += (0,1.76) -= (0,1.45)
  };
\addlegendentry{Alg.~\ref{alg:verdict}: \textsc{unknown}}
\end{axis}
\end{tikzpicture}
\caption{False \textsc{clear} on partitions (confirmation-only monitor) and withheld verdicts
(\textsc{unknown}) on safe sequences (tag-based version, Algorithm~\ref{alg:verdict}), against the
share of critical assets behind a containable gateway. Wilson 95\,\% intervals over
\ScaleSequences{} sequences treat sequences as independent, although sequences on one topology are
correlated. Algorithm~\ref{alg:verdict} gives no wrong verdict and withholds far fewer verdicts than
the tag-based version.}
\label{fig:scale}
\end{figure}

\emph{Frequency.} Missed partitions become more common as more critical assets sit behind a containable gateway, while Algorithm~\ref{alg:verdict} gives no wrong verdict (Fig.~\ref{fig:scale}). We replay \ScaleSequences{} generated sequences, \ScaleViolations{} of them partitions, over \ScaleTopologies{} tiered topologies of \ScaleNMin{}--\ScaleNMax{} assets. The confirmation-only monitor clears \ScaleSilentClearAtZero\,\% of partitions when no critical asset is behind such a gateway and \ScaleSilentClearAtOne\,\% when all are. The dispatch-assuming monitor raises false flags on \ScaleFalseFlagMin--\ScaleFalseFlagMax\,\% of safe sequences, and on \ScaleDeadAgentFalseFlag\,\% when an agent is terminated before commands are sent to it. Algorithm~\ref{alg:verdict} withholds a verdict on \RevScaleBracketUnkMin--\RevScaleBracketUnkMax\,\% of safe sequences, against \ScaleUnkBenignMin--\ScaleUnkBenignMax\,\% for the tag-based version. The topologies and sequence templates are ours, so the absolute rates depend on that mix.

\emph{Field playbooks.} Public SOAR playbooks contain the isolate-then-act pattern of E1. Of the \FcPlaybooks{} playbooks in the Cortex XSOAR content repository, \FcIsolate{} isolate an endpoint, and \FcSelfBlind{} of these (\FcSelfBlindPct\,\%) later send an action to the isolated endpoint. All of them isolate through an endpoint detection and response tool that keeps the agent's management channel open, so the follow-up can still be confirmed. The corpus therefore shows no playbook that silences its own evidence. This happens only where isolation is enforced at the network layer.

\emph{Cost under injected loss.}\label{sec:cost} The price of soundness is a withheld verdict on some safe actions. We replay the composed suite with each event lost independently at 10, 25 and 50\,\%, six times per trace and rate, and keep the dispatch log as (A1) requires. Algorithm~\ref{alg:verdict} withholds a clear on \RevAlgTenWithheld{}, \RevAlgTwentyFiveWithheld{} and \RevAlgFiftyWithheld{} of the \RevBenignRunsPerRate{} compliant runs per rate, always as \textsc{unknown} and always on the one trace whose capture result was lost. The tag-based version withholds \RevTagTenWithheld{}, \RevTagTwentyFiveWithheld{} and \RevTagFiftyWithheld{}, including \RevTagFalseFlag{} false \textsc{flag} verdicts. Neither version clears a violation.

Holding an action on \textsc{unknown} delays 6 of 144 safe runs under Algorithm~\ref{alg:verdict} (4.2\,\%) and 45 under the tag-based version (31.3\,\%), whereas dispatching on \textsc{unknown} would release 68 of 216 violating runs (31.5\,\%). On the generated sequences, holding delays 8.6\,\% of safe sequences under Algorithm~\ref{alg:verdict} and 43.6\,\% under the tag-based version and releases no violation, whereas dispatching on \textsc{unknown} would release 34.3\,\% of them. If dispatch records are lost, which (A1) excludes, false \textsc{flag} verdicts appear on the compliant capture-then-terminate trace (Section~\ref{sec:soundness}). The two-evaluation shortcut also gives false flags on C4a, which is not monotone, so C4a needs the enumeration branch.

\section{Discussion and Related Work}\label{sec:discussion}

The results bear on the design of automated response and on the assumptions of the guarantees, and they extend prior work on monitoring under incomplete observation.

\subsection{Implications and Threats to Validity}\label{sec:soc}

The results lead to five recommendations for automated response. Response logs should mark actions without an agent result as unconfirmed. Evidence should be collected before containment. Since silencing follows from the action and the collector paths, admission can hold an action that would leave a pending obligation undecidable. Confirmations can travel over a management channel that survives containment. Hunting tools can report the completeness tag of a queried window next to an empty result. Their effect in an operational SOC remains to be measured.

\emph{Deployment.} In a SIEM/XDR platform the monitor sits between the response manager and the broker, as in Fig.~\ref{fig:arch}. It needs the log of the actions it admits, the agent results and heartbeats that the collector already receives, and the network topology with the collector paths, which determines the assets that an action can silence. The evaluated platform does not expose its topology, so a deployment must supply it. For monotone clauses the decision needs two policy evaluations per proposed action, and the enumeration is needed only for the few unconfirmed actions that a non-monotone clause refers to.

\emph{System realism.} On the deployed code path, attacker-controlled log content reaches the prompt
from which the language model chooses the target, and the target is not validated beyond a non-empty
string, so a subnet range reaches \texttt{iptables -I INPUT -s \textless target\textgreater{} -j DROP}
unchanged. The code does not establish that the attacker controls the target, and we report no attack success
rate. The whitelist, the validator and the action vocabulary are those of one SIEM/XDR platform,
and the evaluated network is a stand-in of \ETwoAssets{} assets, because the platform exposes no
machine-readable asset inventory.

\emph{Evaluation generality.} The scenarios were written by the authors, who also developed the
monitors, and establish a detection rate only for that suite. We know of no public corpus of
automated-response traces labelled by outcome. The language-model baselines are one model at
one sample per prompt. We do not establish any field detection rate or behaviour on other networks.

\emph{Guarantee boundaries.} Remark~\ref{prop:sep} and Theorems~\ref{thm:indist} and~\ref{thm:mono}
are proved under their stated premises, Proposition~\ref{thm:opt} under (A1)--(A3), and the counts
are checked exhaustively on the evaluated network. They assume a trusted
dispatch log and authenticated confirmations, and they do not cover network changes outside the
action vocabulary.

\subsection{Related Work}\label{sec:related}

\emph{Intrusion response and SOAR.} Surveys of intrusion response systems classify responses by
selection method, cost model and adaptivity~\cite{stakhanova2007irs}, and SOAR
platforms encode responses as playbooks~\cite{islam2019soar}. Toth and Kruegel evaluate the effect of a single response on
the services that depend on the contained host~\cite{toth2002impact}. We study whether a sequence of responses satisfies a safety
policy, and whether the monitor can still observe it.

\emph{Runtime enforcement.} Temporal rules mined from security traces can be compiled into monitors~\cite{kekatos2026minelocally}. Execution monitors enforce safety
properties~\cite{schneider2000enforceable}, and edit automata extend the enforceable
class~\cite{ligatti2005edit}. Remark~\ref{prop:sep}
restricts the monitor's input, not its computational power.

\emph{Three-valued monitoring.} Bauer et~al.\ give linear temporal logic a three-valued semantics on finite prefixes,
in which a verdict is inconclusive when the prefix can still be extended to both a satisfying and a
violating trace~\cite{bauer2011ltl}. That inconclusive verdict concerns the future of a fully
observed prefix. Our \textsc{unknown} concerns the past, because it leaves open whether actions
already dispatched were executed. Policy auditing over incomplete
logs~\cite{garg2011auditing} and compliance monitoring over incomplete and disagreeing
logs~\cite{basin2013incomplete} also return a third verdict when log entries are missing. There the
missing entries are given, while here the supervised actions cause them.

\emph{Monitoring over unreliable channels.} Monitors have been given traces with uncertain
recording~\cite{wang2012uncertainty} or lost events~\cite{joshi2017lossy}, and distributed monitors return sound verdicts under incomplete evidence~\cite{kekatos2026incomplete}. In those
works the loss is exogenous, and in ours the monitored actions cause it. Kauffman et~al.\ define monitorability
over trace mutations such as loss, corruption, repetition, reordering and constrained,
domain-specific mutations~\cite{kauffman2019unreliable,kauffman2021unreliable}. The silencing of
Section~\ref{sec:endomon} is such a mutation, and Theorem~\ref{thm:indist} can be read as a
non-immunity result for $\Ppart$ under it. In our model the
mutation is generated by the executed actions through the collector paths, so it can be predicted
before an action is admitted. Assumption-based runtime verification reasons about unobserved behaviour with a system
model~\cite{cimatti2022abrv}, and the silencing relation could serve as such an assumption. Algorithm~\ref{alg:verdict} is a
belief-state monitor over the possible executions. What this paper adds is the silencing mechanism that
derives the indistinguishable executions from the topology and the containment actions, and the
monotonicity that reduces their enumeration to two evaluations.

\emph{Runtime enforcement for language-model agents.} Agent-C, AgentLTL, AgentSpec and a policy enforcement
point for Model Context Protocol agents enforce temporal or cross-step policies on tool
calls~\cite{kamath2025agentc,elkoussy2026agentltl,wang2026agentspec,wang2026mcppolicy}. Progent restricts each call by
privilege~\cite{shi2025progent}, so it falls under Remark~\ref{prop:sep}. Kekatos et~al.\ apply
runtime verification offline to tool-using agents, where the traces are given and are not degraded
by the supervised actions~\cite{agentrv2026}, and check language-model-enabled autonomous agents and swarms in simulation~\cite{kekatos2026multiaspect,kekatos2026swarm}. Hierarchical monitors check security properties over edge-IoT streams~\cite{hierrv2025,hybridrv2026}. The trace-level enforcers can express the same-call
pairs of Section~\ref{sec:scs}, and none of them treats evidence completeness as policy state.

\section{Conclusion}\label{sec:conclusion}

In this paper, we study the admission of automated response actions when the actions themselves remove the evidence about earlier actions. We show that no validator that checks one action at a time is both sound and complete for any of the five obligation classes. When containment silences the hosts that later actions target, no two-valued monitor is both sound and complete for a reachability requirement, even with the silenced sets observed. A monitor that brackets the possible executions between the confirmed and the dispatched actions is sound under (A1)--(A3). Results obtained on generated topologies indicate that it gives no wrong verdict and withholds far fewer verdicts than a monitor that requires complete evidence. On the response path of a real SIEM/XDR platform, the monitors that count only confirmed or all dispatched actions each gave a wrong verdict. Future work will carry sequence numbers on agent results, so that the completeness tag also covers result completeness, and will evaluate the monitor on response traces from an operational SOC.

\section*{Acknowledgment}
This work has received funding from the European Union's Horizon Europe research and innovation programme under grant agreement No~101309530 (CyberINTEL-X). The authors used Anthropic's Claude to assist with the editing of the manuscript and the automation of the experiments.

\IEEEtriggeratref{26}
\bibliographystyle{IEEEtran}
\bibliography{refs}

\end{document}